\documentclass[11pt]{WileyMSP-template}

\usepackage{array,makecell}
\usepackage{orcidlink}
\usepackage{amsmath}
\usepackage{amssymb}
\usepackage{siunitx}

\begin{document}

\pagestyle{plain}

\title{High-Contrast, Low-Ambiguity RF Detection Using (111)-Aligned NV Ensembles in Diamond}

\maketitle

\author{Paul Haas*\,\orcidlink{0009-0004-0099-3169},}
\author{Volker Cimalla\,\orcidlink{0000-0001-8531-1892},}
\author{Felix Hoffmann\orcidlink{0009-0005-5649-7858},}
\author{Marina Davydova\orcidlink{0000-0002-5152-4328},}
\author{Michael Kunzer\,\orcidlink{0009-0004-9864-1312},}
\author{Patricie Merkert\,\orcidlink{0009-0004-2544-0843}}

\begin{affiliations}

Address\\Fraunhofer Institute for Applied Solid State Physics IAF, Tullastr. 72, Freiburg, 79108, Germany\\
Email Address:\\paul.haas@iaf.fraunhofer.de

\end{affiliations}


\begin{abstract} Magnetically biased ensembles of nitrogen-vacancy (NV) centers in diamond are an emerging and promising quantum platform for broadband radio-frequency sensing.
However, their performance is limited by simultaneous contributions of all four crystallographic NV axes, which degrade sensitivity and create frequency ambiguities. Here, we demonstrate a radio-frequency spectrum analyzer with quasi-single-axis ensemble response based on a
$(111)$-oriented diamond facet hosting out-of-plane-oriented NV centers. This crystallographic arrangement enables two independent mechanisms for enhancing NV selectivity. First, signal isolation arises from NV optical dipole-related effects, namely selective laser excitation and the anisotropy of fluorescence emission. Second, preferential NV incorporation during chemical vapor deposition (CVD) growth, which strongly favors the out-of-plane $[111]$ orientation, further enhances NV selectivity. In our detector platform, the optical signal isolation effect alone provides a $1.93$-fold relative sensitivity improvement over a $(100)$ facet geometry. Preferential CVD growth gives an atomic alignment ratio of 86\% in a \qty{12}{\micro \meter}-thick NV layer. Combining this growth-induced alignment with the optical effects yields an effective signal isolation of 95\% and a $3.92$-fold improvement in relative sensitivity, a $3.65$-fold increase in ODMR contrast to 14.6\%, and a substantial reduction in intrinsic frequency ambiguities for NV-based RF detection.
\end{abstract}

\section{Introduction}
Nitrogen-vacancy (NV) color centers in diamond are an emerging and promising quantum sensing platform for broadband RF detection, offering room-temperature operation, low technical overhead, and a compact system form factor \cite{Chipaux2015}. By circumventing conventional digital signal processing, this technique enables real-time broadband spectrum analysis for applications such as cognitive radio networks, radar, wireless communications, navigation, electromagnetic compatibility, and biomedical monitoring. Recent studies have demonstrated a dynamic range of up to \qty{65}{\decibel} \cite{Zhou2025}, multi-gigahertz real-time bandwidths, detection frequencies up to \qty{25}{\giga\hertz} \cite{Magaletti2022}, and the analysis of real-world telecommunication signals \cite{KarcherMA,Haas2025FieldableNVC}.
\begin{figure}[h!]
	\includegraphics[width=\linewidth]{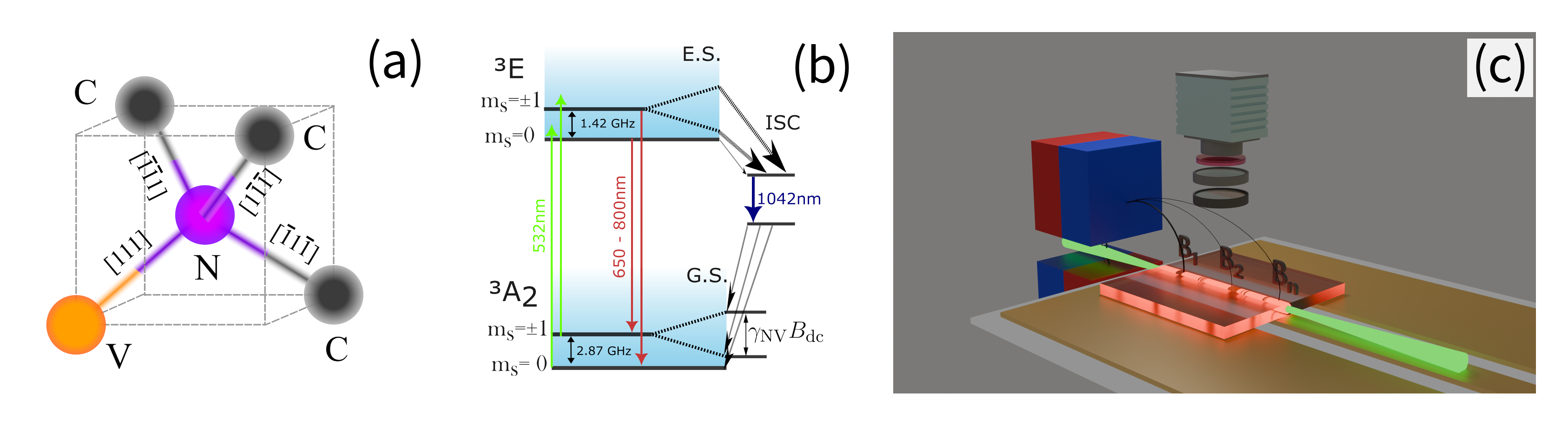}
	\caption{NV-diamond-based RF spectrum analysis. (a) NV center in the diamond carbon lattice (C) with four possible crystallographic orientations. (b) Energy-level structure and transitions of the NV center. (c) Schematic of NV-based broadband RF detection, comprising the NV diamond, laser excitation (green), imaging optics and camera, magnetic bias field, and microwave coupling structure (gold, coplanar waveguide). Resonant RF signals are encoded as spatial reductions in red fluorescence. Further details are provided in the text.}
	\label{fig:intro}
\end{figure}
The principle of this technology relies on aligning a magnetic bias field with one of the four crystallographic NV orientations, and this axis alone ideally contributes to the signal. The presence of the remaining NV orientations is detrimental because they produce a constant fluorescence background, and their ODMR response creates frequency ambiguities. Although microwave dipole selection rules can suppress certain frequency ambiguities in NV ensembles~\cite{Alegre2007PRB, Mrozek2015Circular, Muenzhuber2020PolarizationNV}, these methods do not improve the optical contrast. Isolating the fluorescence of a single NV family therefore remains essential. The combination of polarized laser excitation and polarization-selective fluorescence detection offers significant potential for RF signal analysis by enhancing the relative optical contrast and enabling more than a two-fold increase in sensitivity, as demonstrated in Ref.~\cite{Magaletti2024SciRep}. Nevertheless, polarization-selective effects alone are insufficient for complete isolation of a single NV orientation, necessitating additional discrimination mechanisms.
\newline \medskip

In this work, we pursue a material-based approach to isolate a single NV orientation in dense ensembles by employing out-of-plane-oriented NV centers in a $(111)$ facet. Preferential incorporation during CVD growth can strongly favor the $[111]$-oriented NV family, enabling up to a fourfold increase in ODMR contrast for alignment ratios greater than $99\%$ \cite{Ozawa2017AlignedNV, Pham2012PRB} while reducing the multi-axis response that causes frequency ambiguities in RF sensing. Beyond this growth-induced effect, fluorescence signal isolation is also influenced by the optical properties of the NV center, namely polarization-selective excitation and anisotropic fluorescence emission. Both effects arise from the optical dipole structure of the NV center and are particularly advantageous in a $(111)$ facet. 
We develop an ODMR-free, all-optical characterization method to quantify the contributions of both mechanisms. Furthermore, we present a versatile magnetic bias-field topology for NV RF detection that is fully compatible with $\{111\}$ and other diamond facets.

\section{Methods}
\label{sec:methods}
The NV color center in diamond consists of a substitutional nitrogen atom (N) adjacent to a lattice vacancy site (V), defining the NV axis (Figure~\ref{fig:intro}a). In total, there are four crystallographic directions along which this lattice point defect can be oriented. The NV center's simplified energy-level structure is shown in Figure~\ref{fig:intro}b. The ground state (G.S.) and excited state (E.S.) are spin triplets (\(^3\mathrm{A}_2\) and \(^3\mathrm{E}\), respectively). Under continuous laser excitation (typically \qty{532}{\nano\meter}), the system is polarized into the brighter \(m_s = 0\) state. Population in the excited-state \(m_s = \pm 1\) sublevels is more likely to decay through a nonradiative intersystem crossing (ISC) back into the bright \(m_s = 0\) state. When a resonant microwave field transfers population between the \(m_s = 0\) and \(m_s = \pm 1\) sublevels of the ground or excited state, the fluorescence ($\sim\qtyrange{650}{800}{\nano\meter}$) decreases, forming the basis of optically detected magnetic resonance (ODMR), i.e., the optical readout of electron spin resonance (ESR) of the NV center.
\newline \medskip
In absence of a magnetic field, the ESR transitions between the \(m_s = 0\) and the degenerate \(m_s = \pm 1\) sublevels occur at \(\nu_{gs} = \qty{2.87}{\giga\hertz}\) for the ground state and at \(\nu_{es} = \qty{1.42}{\giga\hertz}\) for the excited state. Application of a static magnetic field $B_{\mathrm{DC}}$ induces a Zeeman shift and alters the ESR frequencies depending on the field components parallel (\(B_{\parallel}\)) and transverse (\(B_{\perp}\)) to the NV axis \cite{DO, Rondin2014NVReview}. For a field aligned with the NV axis, the transition frequencies are
\[
\nu_{\pm} = \nu_0 \pm \gamma_{\mathrm{NV}} B_{\parallel},
\]
with \(\gamma_{\mathrm{NV}} = \qty{28}{\giga\hertz\per\tesla}\) denoting the electron gyromagnetic ratio. A transverse field component \(B_{\perp}\) induces additional shifts and mixing of the energy sublevels.
\newline \medskip

In the NV-based RF detection scheme employed in this work, frequency information is encoded into a spatial ESR pattern by applying a magnetic-field gradient along the NV ensemble (Figure~\ref{fig:intro}c), as originally demonstrated by Chipaux \textit{et al.}~\cite{Chipaux2015}. NV centers at different positions along the gradient experience distinct Zeeman shifts, resulting in position-dependent resonance frequencies.
The NV ensemble is optically excited and imaged onto a (line) camera. Typically, the laser is coupled in through a side facet into the crystal as indicated in Figure~\ref{fig:intro}c. The thus-excited ensemble spans from a few hundred \si{\micro\meter} to several \si{\milli\meter} in length, requiring a widefield imaging setup. After pixel-ESR calibration, spectral readout is achieved optically via local ODMR, with resonant components of an unknown RF signal appearing as intensity drops at the corresponding spatial positions. This direct optical-domain readout eliminates the need for subsequent signal-processing steps, such as fast Fourier transforms (FFTs) or frequency sweeps \cite{Magaletti2022}.\newline \medskip

\subsection{Optical Signal Isolation}
\label{sec:sig:isolation}
\begin{figure}[h!]
	\centering
	\includegraphics[width=\linewidth]{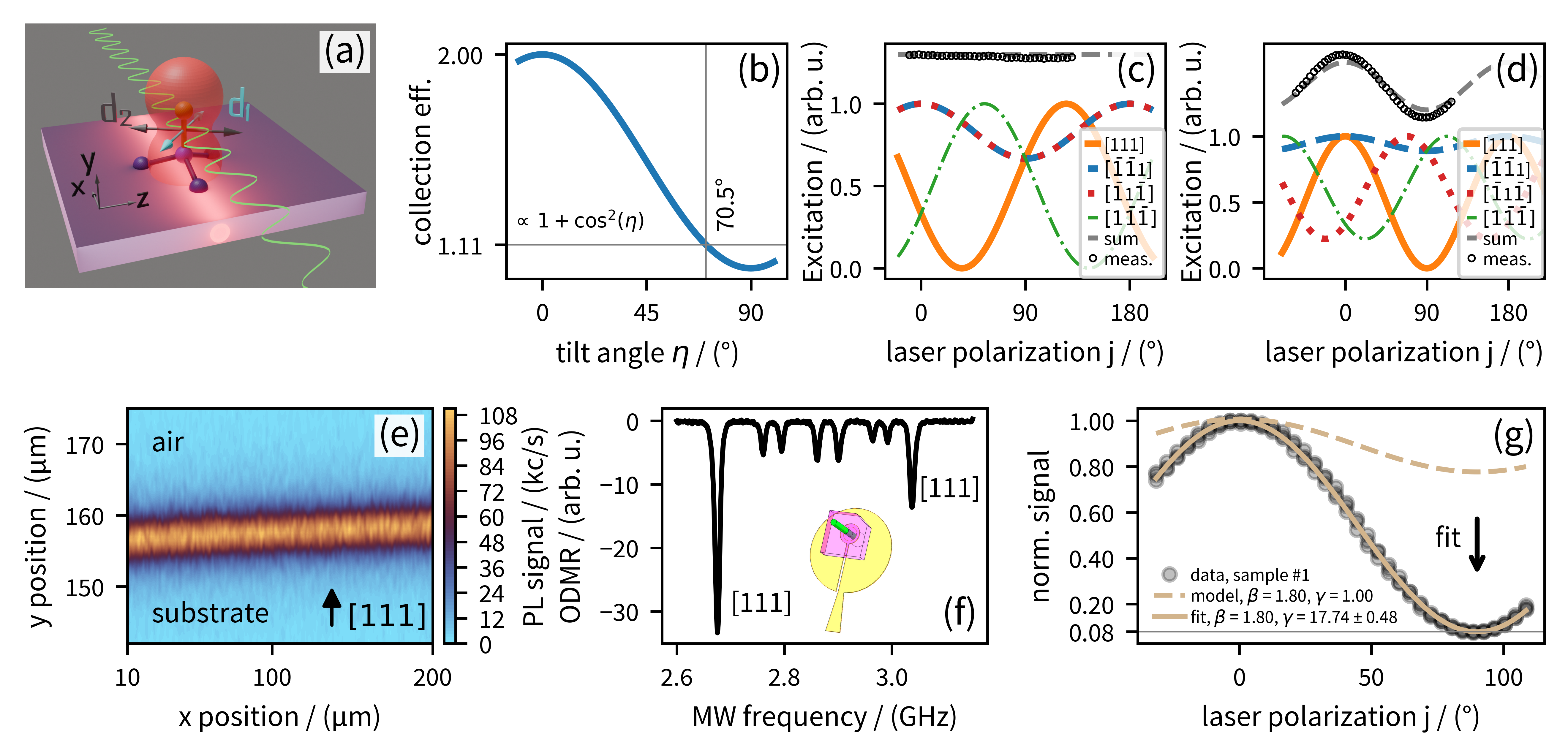}
	\caption{Signal-isolation mechanisms. (a) NV center in a $(111)$-oriented facet with laser propagation along $[\bar{1}\bar{1}2]$ (laser electric field shown in green). Total emission lobe (red) of the $[111]$ family (orange) resulting from dipoles \(d_1\) and \(d_2\). (b) Normalized optical collection efficiency as function of NV-axis tilt relative to readout axis. (c) Polarization-selective excitation of an NV ensemble in crystal with $(100)$ main facet and laser path along $\langle 110 \rangle$ direction. Note, sum and measured (meas.) values refer to the normalized signal, not excitation. (d) Laser excitation for the configuration shown in panel (a). (e) Photoluminescence (PL) scan of preferentially grown $(111)$ NV layer. (f) ODMR characterization. The inset shows the measurement configuration: diamond on a ring-type antenna \cite{Sasaki2016}.  (g) All-optical extraction of the material-based scalar factor \(\gamma\). Data points sampled at different $xz$ positions within the epitaxial NV layer. }
	\label{fig:isolation}
\end{figure}

For an NV ensemble grown conventionally, the four NV directions are equally populated, i.e., $N_{111} = N_{1\bar{1}\bar{1}} = N_{\bar{1}1\bar{1}} = N_{\bar{1}\bar{1}1} = 1$. Without any enhancement or suppression mechanisms, the contribution of one family to the total signal is:
\begin{equation}
	f_{\mathrm{111}}
	=
	\frac{N_{111}}
	{N_{111}+N_{1\bar{1}\bar{1}}+N_{\bar{1}1\bar{1}}+N_{\bar{1}\bar{1}1}}
	= \frac{1}{4} = 25\%.
\end{equation}
To account for mechanisms that enhance or suppress the contribution of a given NV family, we define effective scalar correction factors. In our samples and experimental configuration, these factors are selective laser excitation ($\alpha$), NV emission anisotropy ($\beta$), and preferential CVD growth ($\gamma$). The effective contribution of the targeted NV family is then \begin{equation} 
	f_{\mathrm{eff}} = \frac{\alpha \beta \gamma} {\alpha \beta \gamma + 3}.
	\label{eq:effective}
	 \end{equation} 
In this and the following section, each of the three scalar factors is quantified, providing a descriptive measure that allows for a direct comparison of their effects on signal isolation and sensitivity. \newline \medskip
The top row of Figure~\ref{fig:isolation} provides an overview of the optical signal-isolation mechanisms in our investigated samples. Figure~\ref{fig:isolation}a schematically shows a $[111]$-oriented NV center (orange) in a $(111)$ main facet pumped normal through a \((\bar{1}\bar{1}2)\) side facet by a laser (electric field in green). The NV center's excited-state manifold, $^3E$, is orbitally doubly degenerate due to the $C_{3v}$ symmetry of the defect. This degeneracy gives rise to two optical transition dipoles, $d_1$ and $d_2$. Both dipoles are mutually orthogonal and perpendicular to the NV symmetry axis \cite{Epstein2005, Hossain2008AbInitioNV}. The excitation efficiency is determined by the projection of the laser electric field \(\mathbf{E}\) onto the two dipole axes. At room temperature, the fluorescence intensity $I_{NV}$ is proportional to the sum of the absorption probabilities of both dipoles \cite{NovotnyHecht2012, Abtew2011DynamicJTE}:
\begin{equation}
	I_{\mathrm{NV}} \propto  \left|\mathbf{E}\cdot\mathbf{d}_1\right|^2 + \left|\mathbf{E}\cdot\mathbf{d}_2\right|^2.
\end{equation}
Derivation and application of the corresponding laser-excitation model are described, for example, in Refs.~\cite{Reuschel2022PolarimetricODMR, MartinezMendez2026LaserOptimizationNV, Magaletti2024SciRep}. \newline \medskip Fluorescence emission is likewise dipole-dependent: it is maximal perpendicular to the dipole axis and vanishes along it \cite{NovotnyHecht2012, Hecht2018Optik}. When imaging the NV center along its axis ($y$ direction in Figure~\ref{fig:isolation}a), light emitted from the $[111]$-oriented dipole plane is collected most efficiently. The derivation of this effect is provided in the Supporting Information, and the resulting angle-dependent collection efficiencies are shown in Figure~\ref{fig:isolation}b. The normalized collection efficiency reaches its maximum value of $2$ when the NV axis is aligned with the optical axis of the readout system, corresponding to $\eta=\qty{0}{\degree}$. The remaining NV orientations shown in Figure~\ref{fig:isolation}a (purple) are tilted by \qty{70.5}{\degree} with respect to the optical readout axis and are therefore collected less efficiently. The ratio of these collection efficiencies defines the enhanced signal-collection factor for the $[111]$ orientation. For the $(111)$ readout geometry, this yields the first of the two optical enhancement factors, $\beta = \frac{2}{1.11} = 1.80$. \newline \medskip

To quantify the laser-excitation-related enhancement factor $\alpha$, we consider a different crystallographic NV configuration. Figure~\ref{fig:isolation}c models the laser excitation of an ensemble in a crystal with $(100)$ main facet and laser path along $\langle 110 \rangle$ direction with two NV families lying in-plane of the $\{110\}$-oriented laser entry facet (cf.~Figure~\ref{fig:halbach}c). At a certain laser polarization angle, here $j=\qty{90}{\degree}$, all four NV families can be excited equally (factor 0.667). When imaging the ensemble through the $(100)$ main facet, all NV orientations exhibit identical collection angles and, consequently, identical collection efficiencies of $1+\cos^2(54.7^\circ) \approx 1.33$. This configuration serves as one of two reference diamonds for the ODMR experiments presented later (sample \#4, Section~\ref{sec:experiment}), as no NV family is preferentially enhanced or suppressed and each contributes 25\% to the total signal. Measurements confirm that the total fluorescence is independent of laser polarization. Nevertheless, the model shows that laser polarization can increase the excitation of an individual NV family up to the maximum of $1.00$ which corresponds to $37.5\%$ of the total excitation or signal. For the $[111]$ orientation, this maximum occurs at $j\approx\qty{125}{\degree}$. Substituting $f_{\mathrm{eff}} = 37.5\%$  and $\beta=\gamma=1$ into Eq.~\eqref{eq:effective} yields the effective, laser-induced signal-enhancement factor, $\alpha=1.80$.
Figure~\ref{fig:isolation}d models the selective laser excitation for the $(111)$ configuration shown in Figure~\ref{fig:isolation}a. Note that, for  $j=\qty{0}{\degree}$, the laser electric field is defined to lie entirely within the $xz$-plane. This configuration corresponds to another non-preferential reference NV diamond used later in the ODMR experiments (sample \#3, Section~\ref{sec:experiment}). The total sampled signal modulation (black data points) thereby follows  the excitation of the $[111]$ family. When enhancing the $[111]$ contribution in the model by factor $\beta = 1.80$ (dashed grey line), the signal modulation is reconstructed, indicating an enhanced collection efficiency for this family. Setting $\alpha = \beta = 1.80$ and $\gamma = 1$ in Eq.~\eqref{eq:effective} yields \(f_{\mathrm{eff}} = 51.9\%\). Thus, the effective signal contribution of the $[111]$-oriented family in this configuration is factor $51.9\% / 25\% \sim 2.08$ larger than its abundance in the material, corresponding to the anticipated improvement in ODMR contrast.

\subsection{Preferential Alignment}
The bottom row of Figure~\ref{fig:isolation} presents the most relevant characterization results for the preferentially grown $(111)$ NV layer (sample \#1, Section~\ref{sec:experiment}). A description of the corresponding CVD growth process is provided in the Supporting Information. Figure~\ref{fig:isolation}e shows a confocal photoluminescence (PL) scan of the approximately \qty{12}{\micro \meter}-thick NV layer, which here appears thinner due to the diamond refractive index \cite{Luo2023NVEnsemble}. The ODMR spectrum (Figure~\ref{fig:isolation}f) indicates preferential alignment along the $[111]$ direction. 
However, this measurement alone does not allow direct quantification because of (1) varying microwave-field and laser-field projections onto the individual NV axes, (2) anisotropic NV emission, and (3) the antenna $S$-parameters. Tahara~\textit{et al.}~\cite{Tahara2015SelectiveAlignment} describe a Rabi-based model that uses a calibration sample and a setup-specific empirical correction factor to extract an alignment ratio from measurements such as that shown in Figure~\ref{fig:isolation}f. \newline \medskip

In contrast, our all-optical approach described below separates material-related effects from dipole-related effects and models the ensemble response for arbitrary excitation and readout configurations. The excitation and detection models developed in the previous subsection are combined with polarization-resolved laser excitation of the preferentially grown NV ensemble (Figure~\ref{fig:isolation}g). The laser is coupled through a side facet into the NV layer and fluorescence is collected through the $(111)$ main facet, as depicted in Figure~\ref{fig:isolation}a. The dashed tan curve represents the modeled and normalized total intensity, including the enhanced collection factor of $\beta = 1.80$ for the $[111]$ family, but without considering preferential growth effects, i.e., $\gamma = 1.00$. The measured total signal (grey markers) exhibits a substantially stronger modulation, indicating a high degree of preferential alignment. The enhancement factor $\gamma$ for the $[111]$ direction is fitted such that the modeled total signal (solid tan curve) agrees with the data points, revealing a material-based enhancement factor of $\gamma \approx 17.74$. Based on this value, the effective alignment ratio of our sample in the ideal experimental configuration is
\begin{equation}
	f_{\mathrm{eff}}=\frac{\alpha \cdot \beta\cdot\gamma}{\alpha \cdot \beta\cdot\gamma +3} =\frac{1.80 \cdot 1.80\cdot 17.74 }{1.80 \cdot 1.80 \cdot 17.74+3} \approx 95\%.
\end{equation}
For this degree of effective alignment or signal isolation, an ODMR contrast improvement by a factor of $95\%/25\% = 3.80$ is expected. The intrinsic crystallographic alignment ratio, which we term the atomic alignment ratio $f_{atom}$, represents the true material effect and is obtained by setting the
optical enhancement factors to $\alpha = \beta =1$:
\begin{equation}
	f_{\mathrm{atom}}=\frac{\gamma} {\gamma +3 } =\frac{17.74}{17.74 +3} \approx 86\%.
\end{equation}

\subsection{RF Sensor Platform}
\label{sec:experiment}
Table~\ref{tab:nvdiamonds} summarizes the NV diamond samples used in this work. For each sample, a laser-entry facet was cut and polished into a side face of the crystal. Samples \#1--\#3 were fabricated in-house while the undoped substrates used for preferential CVD overgrowth were obtained from external suppliers. Sample \#3 was laser-cut from a larger CVD-grown $\{100\}$ diamond cube (see Ref.~\cite{Haas2025FieldableNVC}). Sample \#4 was purchased from Element Six (Oxford, UK).\newline 
%\begin{table}[htbp]
%	\centering
%\caption{NV diamonds used in this work. Samples \#1 and \#2 were grown preferentially, whereas samples \#3 and \#4 exhibit a statistically equal NV distribution.}
%	\label{tab:nvdiamonds}
%	
%	\begin{tabular}{
%			c
%			c
%			c
%			c
%			c
%			c
%		}
%		\hline
%		\textbf{Sample} &
%		\textbf{Orientation} &
%		\textbf{NV structure} &
%		\textbf{Dimensions} &
%		\textbf{NV conc.} &
%		\textbf{Notes} \\
%		\hline
%		
%		$\#1$ &
%		$(111)$ main &
%		\qty{12}{\micro \meter} layer &
%		$1.5\!\times\!1.5\!\times\!0.3\,\mathrm{mm^3}$ &
%		30 ppb &
%		pref. aligned, $^{12}\mathrm{C}$ \\
%		
%		$\#2$ &
%		$(111)$ main &
%		\qty{30}{\micro \meter} layer &
%		$1.0\!\times\!1.5\!\times\!0.3\,\mathrm{mm^3}$ &
%		50 ppb &
%		pref. aligned \\
%		
%		$\#3$ &
%		$(111)$ main, $(\bar{1}\bar{1}2)$ side  &
%		bulk &
%		$1.0\!\times\!3.0\!\times\!0.3\,\mathrm{mm^3}$ &
%		40 ppb &
%		\\
%		
%		
%		$\#4$ &
%		$(100)$ main, $\{110\}$ side  &
%		bulk &
%		$4.5\!\times\!4.5\!\times\!0.5\,\mathrm{mm^3}$ &
%		few ppb &
%		\\
%		
%		
%		
%		\hline
%	\end{tabular}
%\end{table}

\begin{table}[htbp]
	\centering
	\caption{NV diamonds used in this work. Samples \#1 and \#2 were grown
		preferentially, whereas samples \#3 and \#4 exhibit a statistically equal
		NV distribution.}
	\label{tab:nvdiamonds}
	\begin{tabular}{cccccc}
		\hline
		\textbf{Sample} &
		\textbf{Orientation} &
		\textbf{NV structure} &
		\textbf{Dimensions} &
		\textbf{NV conc.} &
		\textbf{Notes} \\
		\hline
		\#1 &
		$(111)$ main &
		\qty{12}{\micro\meter} layer &
		$1.5 \times 1.5 \times 0.3$~mm\textsuperscript{3} &
		30 ppb &
		pref.\ aligned, $^{12}\mathrm{C}$ \\
		\#2 &
		$(111)$ main &
		\qty{30}{\micro\meter} layer &
		$1.0 \times 1.5 \times 0.3$~mm\textsuperscript{3} &
		50 ppb &
		pref.\ aligned \\
		\#3 &
		$(111)$ main, $(\bar{1}\bar{1}2)$ side &
		bulk &
		$1.0 \times 3.0 \times 0.3$~mm\textsuperscript{3} &
		40 ppb &
		-- \\
		\#4 &
		$(100)$ main, $\{110\}$ side &
		bulk &
		$4.5 \times 4.5 \times 0.5$~mm\textsuperscript{3} &
		few ppb &
		-- \\
		\hline
	\end{tabular}
\end{table}

\begin{figure}[h!]
	\centering
	\includegraphics[width=1\linewidth]{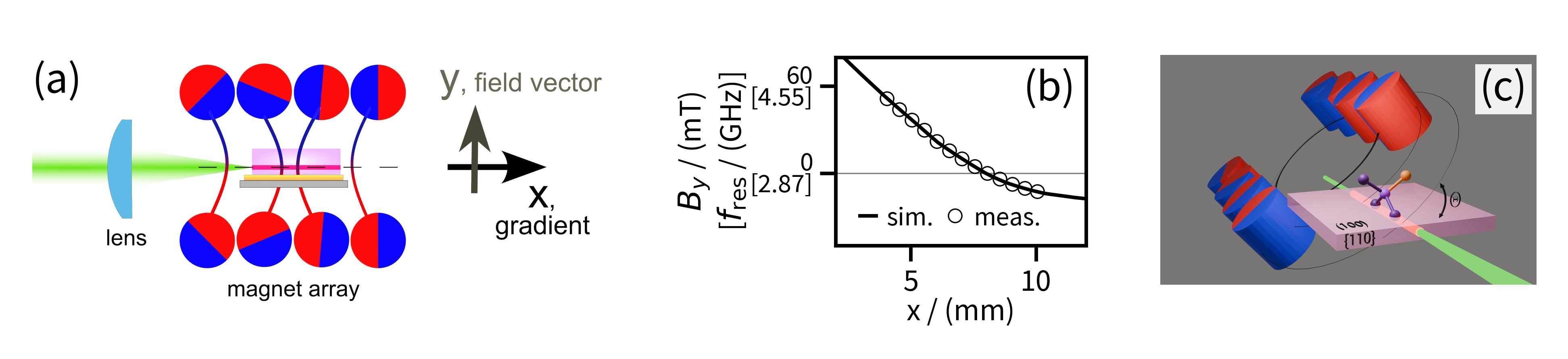}
	\caption{Magnetic bias-field generator. (a) Arrangement of magnet array, optical excitation and NV diamond (pink). (b) Simulated and measured $y$-component of the bias field along a section of the dashed line in (a). The zero-field position lies inside the array, as indicated by the opposing curved lines in (a). (c) Array arrangement for a diamond with a $(100)$ main facet and $\{110\}$ laser-entry facet.}
	\label{fig:halbach}
\end{figure}

As a magnetic bias-field generator, we use an adaptation of a magnetic Halbach undulator, as employed in linear actuators and free-electron lasers \cite{Ma2015DualHalbach, Kuroda2025DualHalbach, Majernik2019CombHalbach}, see Figure~\ref{fig:halbach}a. The array consists of eight cylindrical, diametrically magnetized NdFeB permanent magnets that are rotated relative to each other such that the resulting field gradient points orthogonally to the magnetic-field vector. We define this field topology as the transverse configuration, in contrast to the collinear, longitudinal configuration used in alternative NV-based RF detection schemes. At the center of the array (along the dashed line), the magnetic field is oriented exclusively along $y$, while its magnitude varies along $x$. Figure~\ref{fig:halbach}b shows the $y$-component of the bias field along a section of the dashed line in Figure~\ref{fig:halbach}a. For sensing experiments, the diamonds are positioned at the field-zero crossing at $x=\qty{8}{\milli\meter}$.\newline 

The array body rotates freely about the $x$-axis, which coincides with the laser path defining the active sensing volume (red), as illustrated by the 3D model in Figure~\ref{fig:halbach}c. At \(\theta = \qty{90}{\degree}\), the magnetic field vector is aligned with the $[111]$ direction of the $(111)$ main facet samples, while a field gradient exists along the laser path, cf. also Figure~\ref{fig:isolation}a. Figure~\ref{fig:halbach}c illustrates the magnetic arrangement for our $(100)$ sample \#4, where the $[111]$ direction is tilted by \qty{35.3}{\degree} relative to the main-facet plane. The crystal has a $(100)$ main facet and a $\{110\}$ laser-entry facet, with two NV orientations lying entirely within the plane of the latter. Rotating the magnet array about $x$ aligns the field vector with one of them (orange) while preserving a lateral field gradient. Because the array can be rotated to an arbitrary angle $\theta$, the resulting field is also compatible with crystal main facets hosting (near) in-plane NV orientations, such as \(\{110\}\) or \(\{113\}\). Consequently, our transverse field topology is not restricted to specific crystallographic surface orientations and can be applied to NV diamonds of any growth direction, surface cut, or miscut. \newline \medskip

For the following ODMR experiments, the diamonds are bonded to a microwave coupling structure, i.e., a copper coplanar waveguide on an $\mathrm{Al_2O_3}$ substrate, hereafter referred to as antenna, and placed inside the magnetic gradient field (see also Figure~\ref{fig:result}d). A \qty{532}{\nano\meter} solid-state laser ($M^2 < 1.1$) is focused into the side facet of the crystal to a spot size of $\sim\qty{20}{\micro\meter}$. Polarization is controlled by a half-wave plate, and laser power is set to \qty{38}{\milli\watt}. A mirror above the crystal (not shown) folds the readout path and directs fluorescence emitted through the main facet toward an optical imaging system comprising a 10x Mitutoyo 378-803-3 microscope objective (NA = 0.28), a Thorlabs FGL630 red-pass filter and TTL165-A tube lens, and an Oxford Instruments ZL41 Wave sCMOS camera.

\section{Results and Discussion}\label{sec:results-and-discussion}

\begin{figure}[h!]
	\includegraphics[width=\linewidth]{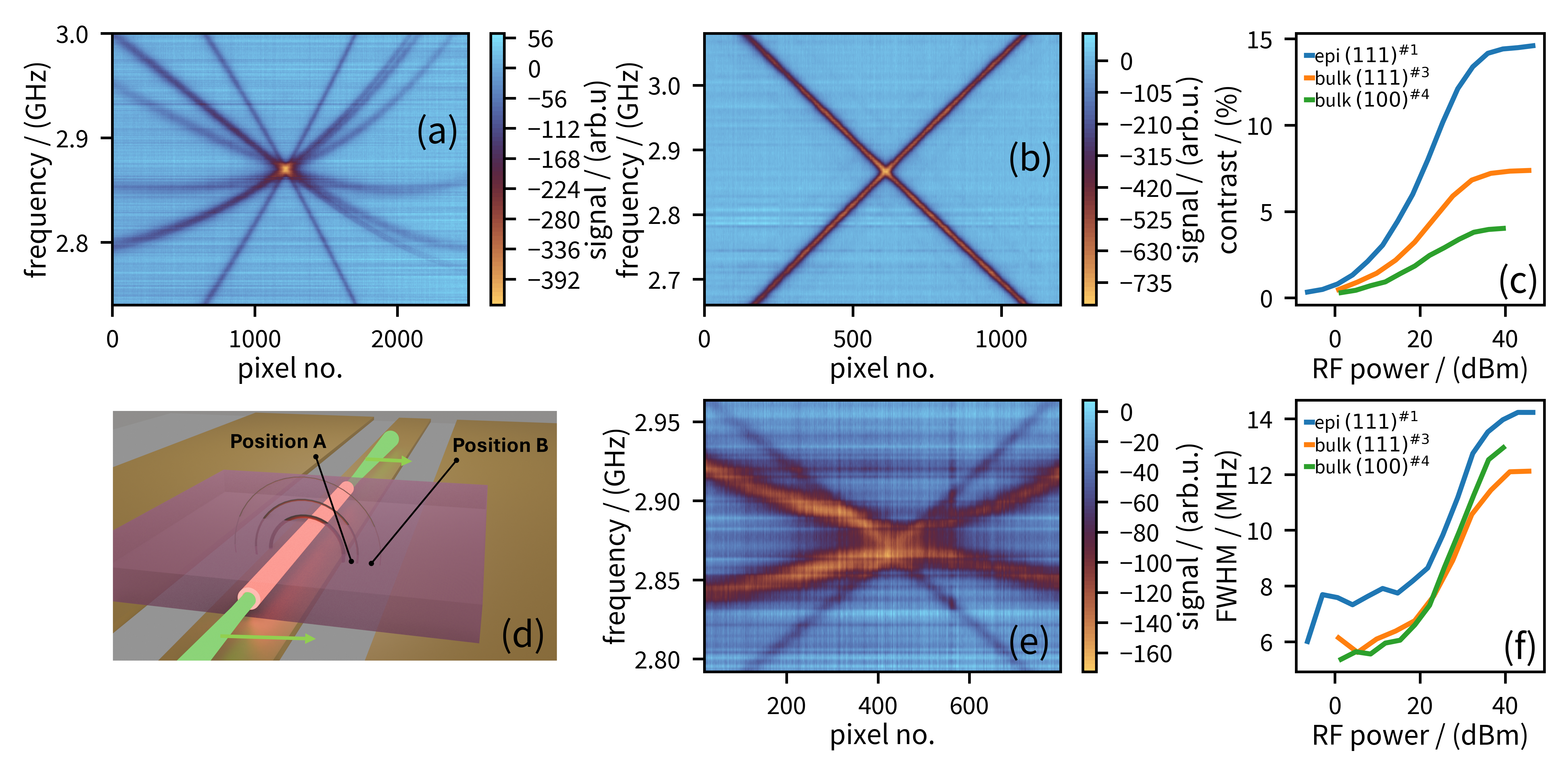}
	\caption{Results. (a) Multiple ODMR responses per pixel lead to strong frequency ambiguities in $(100)$ bulk sample $\#4$. Up to eight resonances can occur per pixel; including the NV excited state (around \qty{1.42}{\giga\hertz}), this number increases to sixteen. (b) ODMR spectrogram of the preferentially grown $(111)$ epitaxial layer (sample $\#2$). (c) ODMR contrast versus RF power. Drive frequency \qty{2.93}{\giga\hertz}. (d) Definition of measurement positions A and B where circles indicate microwave H-field. (e) Suppression of the $[111]$ contribution at position B (see text) reveals presence of the non-$[111]$ NV families in sample $\#1$. (f) ODMR full width at half maximum (FWHM) versus RF power.}
	\label{fig:result}
\end{figure}

Figure~\ref{fig:result}a shows an ODMR spectrogram around the magnetic-field zero-crossing for the $(100)$ bulk sample $\#4$. Sweeping the microwave frequency reveals spatially mapped resonances around \qty{2.87}{\giga\hertz}. The $[111]$-oriented NVs are aligned with the bias field, as identified by their steep and linear frequency evolution. Weak but unintended lateral field components in the magnet array prevent spatial overlap of the non-$[111]$ NVs, representing a worst case for signal interpretation. \newline \medskip
Figure~\ref{fig:result}b shows results obtained for our preferentially grown sample $\#2$. The ODMR contrast of the non-$[111]$ NVs is below the noise floor. The frequency ambiguity is reduced to the ground and excited state transitions (excited state ODMR cf. \cite{KarcherMA, Neumann2009ExcitedStateODMR}). Around the resonance branches, we observe weak satellites at asymmetric frequency offsets of several tens of MHz, which we attribute to interactions with neighboring $^{13}\mathrm{C}$ nuclear spins \cite{Smeltzer2011,Rao2016}. These features are not observed in the $^{12}\mathrm{C}$-enriched sample $\#1$.
Figure~\ref{fig:result}c plots the ODMR contrast for the epitaxial layer sample (epi, $\#1$) and the bulk references ($\#3$, $\#4$) from the weakest detectable RF power up to saturation. Due to optical reflection artifacts from the antenna copper, sensing is performed in the trench between signal line and ground plane (see position definition in Figure~\ref{fig:result}d). The $(111)$ samples are measured at position A and the $(100)$ sample at position B. Although the microwave-field projection onto the $[111]$ NV axis at position A is not optimal due to the H-field curl, it still enables efficient spin driving in our experiments. Note that the H-field vector must point perpendicular to the NV axis for most efficient spin driving (see, e.g., Ref.~\cite{Muenzhuber2020PolarizationNV} for a detailed discussion). Importantly, because the available RF power is not a limiting factor in our signal source, the non-ideal H-field projection merely shifts the contrast curve toward higher microwave powers. \newline \medskip
The maximum ODMR contrast at saturation is 4.0\% for the $(100)$ reference, 7.4\% ($1.85\times$) for the $(111)$ bulk, and 14.6\% ($3.65\times$) for the $(111)$ epitaxial layer. Both enhancement factors are in good agreement with the values anticipated in Section~\ref{sec:methods} ($2.08\times$ and $3.80\times$). The remaining discrepancy may arise from an overestimation of the optical dipole effects and/or the alignment ratio due to experimental imperfections. These imperfections may also include residual laser-induced signal isolation in the $(100)$ reference contrast, thereby enhancing its absolute magnitude. 
Figure~\ref{fig:result}e shows epitaxial layer sample $\#1$ measured at position B. At this location, the microwave H-field vector points along $[111]$, enabling most efficient driving of the non-$[111]$ NV families while strongly suppressing the preferentially oriented $[111]$ family. In addition, we rotate the laser polarization to minimize excitation of the $[111]$ family (cf. Figure~\ref{fig:isolation}d for $j=\qty{90}{\degree}$). The combination of microwave and optical selectivity leaves only a weak residual $[111]$ response. Figure~\ref{fig:result}f plots the ODMR linewidth as a function of RF power, revealing an approximately \qty{2}{\mega\hertz} broader linewidth in the epitaxial layer sample \#1. This broadening is attributed to crystallographic strain, which is also evident in Raman measurements.   \newline \medskip 
The absolute ODMR contrast of 7.4\% achieved in the $(111)$ bulk reference through optical signal isolation exceeds values previously reported for NV-based RF sensor platforms \cite{Magaletti2022,KarcherMA,Zhou2025}, where ODMR contrasts between \qty{1.2}{\percent} and \qty{6}{\percent} were reported. Preferential growth with $86\%$ atomic alignment ratio increases the contrast to $14.6\%$, effectively doubling this figure. To calculate the relative sensitivity improvements, Table~\ref{tab:NV_comparison} provides an overview of the modeled photon counts. The photon count of each family is calculated as the product of its excitation efficiency, collection efficiency, and relative abundance. $I_0$ represents a normalized sum photon count of the ensemble assuming equal NV densities among the samples.
\begin{table*}[h]
	\centering
	\caption{Excitation efficiency (Exc.), collection efficiency (Coll.),
		NV orientation abundance (Abund.), and relative signal contribution (Ratio)
		for conventional $(100)$ bulk, conventional $(111)$ bulk, and
		preferentially aligned (111) epitaxial NV diamond. A statistical abundance among the non-$[111]$ families in the epitaxial layer is assumed.}
	\label{tab:NV_comparison}
	\begin{tabular}{c|cccc|cccc|cccc}
		\hline
		& \multicolumn{4}{c|}{(100) bulk \#4}
		& \multicolumn{4}{c|}{(111) bulk \#3}
		& \multicolumn{4}{c}{(111) epi \#1} \\
		\hline
		NV family
		& Exc. & Coll. & Abund. & Ratio
		& Exc. & Coll. & Abund. & Ratio
		& Exc. & Coll. & Abund. & Ratio \\
		\hline
		$[111]$ & 0.667 & 1.33 & 0.25 & 25\%
		& 1.00 & 2.00 & 0.25 & 52\%
		& 1.00 & 2.00 & 0.8600 & 95.2\% \\
		
		$[\bar{1}\bar{1}1]$ & 0.667 & 1.33 & 0.25 & 25\%
		& 1.00 & 1.11 & 0.25 & 29\%
		& 1.00 & 1.11 & 0.0467 & 2.9\% \\
		
		$[\bar{1}1\bar{1}]$ & 0.667 & 1.33 & 0.25 & 25\%
		& 0.33 & 1.11 & 0.25 & 9.5\%
		& 0.33 & 1.11 & 0.0467 & 0.9\% \\
		
		$[1 \bar{1}\bar{1}]$ & 0.667 & 1.33 & 0.25 & 25\%
		& 0.33 & 1.11 & 0.25 & 9.5\%
		& 0.33 & 1.11 & 0.0467 & 0.9\% \\
		\hline
		$I_0$
		& \multicolumn{4}{c|}{0.887}
		& \multicolumn{4}{c|}{0.961}
		& \multicolumn{4}{c}{1.806} \\
		\hline
	\end{tabular}
\end{table*}
The photon-shot-noise-limited NV sensitivity is defined as \cite{Rondin2014NVReview}
\begin{equation}
	\kappa \propto
	\frac{\Delta\nu}{C\sqrt{I_0}},
\end{equation}
where $\Delta\nu$ is the ODMR linewidth, $C$ is the ODMR contrast, and $I_0$ is the photon count. The linewidth of the epitaxial layer is broadened by a factor of up to $\frac{8\,\mathrm{MHz}}{6\,\mathrm{MHz}} \approx 1.33$ relative to the $(100)$ bulk reference. Inserting the corresponding values and normalizing the sensitivities to that of the $(100)$ bulk reference yields the sensitivity improvement factor for the $(111)$ bulk reference:
\begin{equation}
	\frac{\kappa_{100}}{\kappa_{111,\mathrm{bulk}}}
	=
	\frac{7.4}{4}
	\sqrt{\frac{0.961}{0.887}}
	\approx 1.93,
\end{equation}
and for the $(111)$ epitaxial NV layer:
\begin{equation}
	\frac{\kappa_{100}}{\kappa_{111,\mathrm{epi}}}
	=
	\frac{14.6}{4}
	\frac{1}{1.33}
	\sqrt{\frac{1.806}{0.887}}
	\approx 3.92.
\end{equation}
As detailed above, the experimentally obtained ODMR contrasts were slightly smaller than modelled. According to the model, the sensitivity improvement factors are $\sim 2.17$ for the $(111)$ bulk reference and $\sim 4.08$ for the $(111)$ epitaxial NV layer considering the linewidth broadening.

\section{Conclusion}

We demonstrate broadband RF sensing employing out-of-plane aligned NV centers in a $(111)$-oriented diamond, leveraging both NV signal collection efficiency and preferential NV incorporation for enhanced sensitivity. NV optical dipole-related effects of laser excitation and orientation-dependent collection efficiency enhance the optical signal of the $[111]$-oriented family, providing a $1.93$-fold relative sensitivity improvement over a $(100)$ facet geometry. Preferential CVD growth of an epitaxial NV diamond layer yields an atomic alignment ratio of 86\%, quantified using an ODMR-free characterization method. Integrated into our RF sensor, the combination of all effects yields 95\% signal isolation from the background, a $3.92$-fold improvement in relative sensitivity, a $3.65$-fold increase in ODMR contrast to 14.6\%, and a substantial reduction in NV-intrinsic frequency ambiguities. The current limitations of our approach are primarily associated with strain-induced ensemble broadening in the preferentially grown sample. Nevertheless, the demonstrated advantages clearly outweigh these drawbacks, enabling the highest ODMR contrast reported for a broadband NV-based RF detection platform. Our magnetic bias-field topology is compatible with any NV facet orientation and can be extended to other diamond facets supporting preferential NV growth ($\{100\}$, $\{110\}$, $\{113\}$ \cite{Pham2012PRB,Edmonds2012,LESIK201547}). The experimentally demonstrated magnetic bias scheme could, in principle, also be transferred to other solid-state spin-defect systems, such as the nitrogen-vacancy center in silicon carbide or the boron-vacancy center in hexagonal boron nitride \cite{Das2024BVC_hBN,Jiang2023NV_SiC_RF}.

\medskip
\textbf{Acknowledgements} \par 

This work received funding from the European Defence Fund (EDF) under grant agreement No. 101103417 – project ADEQUADE. Funded by the European Union. Co-funding was provided by the European Union through the Horizon Europe projects “Qu-Test” (ID: 101113901), “Qu-Pilot” (ID: 101113983), and "Quench" (ID: 101135742). Views and opinions expressed are however those of the authors only and do not necessarily reflect those of the European Union or the European Commission. Neither the European Union nor the granting authority can be held responsible for them. 

\section*{Supporting Information}
\label{sec:appendix}

\textbf{Preferential $(111)$ NV Diamond Growth} \newline
A $(111)$-oriented type IIa HPHT diamond substrate with a surface roughness $R_a$ smaller than \qty{1}{\nano \meter} and a miscut angle between main facet and $[111]$ direction of \qty{1.3}{\degree} was used for preferential CVD overgrowth. Prior to growth, the substrate was cleaned in nitric acid for \qty{1}{\hour} at \qty{250}{\degreeCelsius} to remove surface contamination. Polishing damage was removed by etching \qty{1.6}{\micro \meter} in an $O_2$ RIE-ICP step, and the sample cleaned again for \qty{1}{\hour} in nitric acid at \qty{250}{\degreeCelsius}. Growth was performed in a home-built ellipsoidal CVD reactor \cite{SchaetzleCVD}. Before nitrogen addition, an intrinsic buffer layer was grown for \qty{1}{\hour} using methane (98.9\%, $^{12}\mathrm{C}$) at a concentration of 0.5\% and a temperature of \qty{850}{\degreeCelsius}. The active layer was grown with isotopically enriched methane ($^{12}\mathrm{C}$, 6N purity) at a concentration of 0.5\% and a temperature of \qty{850}{\degreeCelsius}. Nitrogen was added at a gas-phase $N/C$ ratio of 4\% for \qty{10}{\hour}, resulting in a \qty{12}{\micro \meter}-thick NV-rich layer with an as-grown NV concentration of \qty{30}{ppb} and a $T_2^*$ time of \qty{260}{\nano \second}. Based on the in situ conversion factor from substitutional nitrogen to NV of approximately $0.33\%$ \cite{Luo2023NVEnsemble, Haas2025FieldableNVC}, we estimate a P1 concentration on the order of \qty{9}{ppm}. The obtained layer exhibits a homogeneous surface morphology with a surface roughness $R_a$ of \qty{12}{\nano \meter}. \newline \medskip

\textbf{Emission Anisotropy of the NV Center} \newline
Besides laser absorption, the NV optical dipoles also govern the emitted radiation. In the far field, the radiated intensity of a single dipole follows the characteristic pattern
\begin{equation}
	I(\varPhi) \propto \sin^2\varPhi = 1-\cos^2\varPhi,
	\label{eq:nv_dipole_radiation}
\end{equation}
where $\varPhi=\angle(\mathbf{d},\mathbf{k})$, with the unit vectors $\mathbf{d}$ and $\mathbf{k}$ denoting the dipole orientation and emission direction, respectively. Emission is maximal perpendicular to the dipole axis ($\varPhi=90^\circ$) and vanishes along it ($\varPhi=0^\circ$) \cite{NovotnyHecht2012, Hecht2018Optik}. For one dipole $\mathbf{d}_1$, with $\cos\varPhi_1 = \mathbf{d}_1 \cdot \mathbf{k}$, the emitted intensity is
\begin{equation}
	I_1 \propto 1-(\mathbf{d}_1 \cdot \mathbf{k})^2.
\end{equation}
Summing the contributions from both mutually orthogonal dipoles $\mathbf{d}_1$ and $\mathbf{d}_2$ gives
\begin{equation}
	I = I_1 + I_2 \propto 2-(\mathbf{d}_1 \cdot \mathbf{k})^2-(\mathbf{d}_2 \cdot \mathbf{k})^2.
	\label{eq:1}
\end{equation}
To construct a simplified detection model, we assume that only light emitted along the optical axis is collected. Following the rationale of Magaletti~et al.~\cite{Magaletti2024SciRep}, this approximation is justified by the low NA and high refractive index of diamond, which result in a small collection cone inside the crystal:
\begin{equation}
	\zeta = \arcsin(\mathrm{NA}/n) \approx \qty{6.7}{\degree},
\end{equation}
with $\mathrm{NA}=0.28$ and $n=2.4$. Using the spherical-coordinate notation of Reuschel \textit{et al.}~\cite{Reuschel2022PolarimetricODMR}, we define the readout direction $\mathbf{k}$ and the NV optical dipoles $\mathbf{d}_1$ and $\mathbf{d}_2$ as 
\begin{equation} \mathbf{k} = \begin{pmatrix} 0\\ 0\\ 1 \end{pmatrix}, \quad \mathbf{d}_1 = \begin{pmatrix} -\sin\epsilon \\ \cos\epsilon \\ 0 \end{pmatrix}, \quad \mathbf{d}_2 = \begin{pmatrix} \cos\eta \cos\epsilon \\ \cos\eta \sin\epsilon \\ -\sin\eta \end{pmatrix}, \end{equation} 
where $\eta$ denotes the polar angle, i.e., the tilt of the NV axis relative to the optical axis ($\mathbf{k}$ direction), and $\epsilon$ is the azimuthal angle in the $xy$-plane. Substitution into Eq.~\ref{eq:1} yields an expression for the emission intensity as a function of NV-axis tilt relative to the optical axis of the readout system:
\begin{equation}
	I(\eta) \propto 1+\cos^2\eta.
	\label{eq:tiltintensity}
\end{equation}
When imaging along the $[111]$ direction, i.e., with the optical axis normal to the $(111)$ surface plane, the collected intensity is $I_{111}(\qty{0}{\degree}) = 2$. For the remaining non-$[111]$ directions, which are tilted by \qty{70.5}{\degree} with respect to the optical axis, we obtain $I(\qty{70.5}{\degree}) = 1.11$. The ratio $\beta$ of both intensities describes the enhanced collection factor for the $[111]$ family arising from NV emission anisotropy and favorable orientation of the readout system:
\begin{equation}
	\beta = \frac{I_{111}}{I} = \frac{2}{1.11} \approx 1.80.
\end{equation}
\medskip

\bibliographystyle{unsrt}
\bibliography{myrefs}

\end{document}